\documentclass[pdflatex,sn-basic,Numbered]{sn-jnl}

\usepackage{graphicx}%
\usepackage{amsmath,amssymb,amsfonts}%
\usepackage{xcolor}%
\usepackage{textcomp}%
\usepackage{manyfoot}%
\usepackage{booktabs}%
\usepackage{array}%
\usepackage{url}%

\newcommand{\fl}[1]{\textsc{#1}}

\newcommand{\para}[1]{\noindent\emph{#1}\ }

\newsavebox{\figbox}
\newcommand{\infig}[1]{%
  \sbox{\figbox}{\includegraphics{#1}}%
  \ifdim\wd\figbox>\textwidth
    \includegraphics[width=\textwidth]{#1}%
  \else
    \usebox{\figbox}%
  \fi}

\begin{document}

\title[Arch2Sim]{Arch2Sim: An Architecture-to-Simulator Agent for Generating and Evolving Microarchitectural Models from Design Descriptions}

\author[1]{\fnm{Siqing} \sur{Fu}}\email{fusiqingnudt@nudt.edu.cn}

\author[2]{\fnm{Xin} \sur{Liu}}\email{yyylx@263.net}

\author*[1]{\fnm{Feng} \sur{Guo}}\email{gf90966@163.com}

\affil*[1]{\orgname{Jiangnan Institute of Computing Technology}, \orgaddress{\city{Wuxi}, \country{China}}}

\affil[2]{\orgname{National Research Center of Parallel Computer Engineering and Technology}, \orgaddress{\city{Beijing}, \country{China}}}

\makeatletter
\g@addto@macro\auaddress{\par ORCID iDs: \href{https://orcid.org/0000-0001-7732-4140}{0000-0001-7732-4140} (S. Fu), \href{https://orcid.org/0000-0002-7870-6535}{0000-0002-7870-6535} (X. Liu).}

\makeatother

\abstract{Microarchitectural models of cycle-level simulators are usually written by hand, a bottleneck of pre-silicon performance evaluation. Large language models (LLMs) have been used to build accelerator simulators, mostly standalone programs with regular structure. Processor microarchitectural models must be embedded in an established simulator, whose interfaces are difficult for LLMs. We present Arch2Sim (A2S), an agent that generates and evolves microarchitectural models in gem5 from design descriptions. By interface-semantics decoupling, the mechanical layer generates the interface and the LLM writes only the semantics. Of the 30 gem5 modules modeled, 21 match the native implementations within 0.3\% and 16 are bit-exact. Evolution raises the geometric mean instructions per cycle of a basic replacement policy by 43.9\%, above the strongest native policy. With the same LLM, a general-purpose agent given only the task statement generates 1 of 6 modules; A2S generates all 6. LLM agents can build microarchitectural models in established simulators.}


\maketitle

\section{Introduction}\label{sec:intro}

Domain-specific accelerators (DSAs) have become a major direction for improving processor performance~\cite{hennessy2019goldenage}. Because application requirements are diverse, processor designs must iterate faster, and pre-silicon evaluation must be completed in less time. Performance modeling is an important part of pre-silicon evaluation. Analytical models are fast, but they can hardly represent the timing behavior of a specific mechanism, and their accuracy decreases as architectures grow more complex~\cite{xia2026simulatorcoder}. Cycle-level simulation is therefore an important tool of performance modeling in the pre-silicon stage. The efficiency of evaluation, however, depends on the manual implementation of the microarchitectural models inside the simulator, and microarchitectural modeling has thus become a bottleneck of the design flow.

Large language models (LLMs) offer a new possibility for this step. An LLM can understand an architecture document written in natural language and can also write code. In chip design, hardware-software co-design and register transfer level (RTL) generation have begun to attract research~\cite{guo2025survey,yang2026verilogsurvey}, and the question has shifted from whether LLMs are usable to where their capability ends~\cite{xu2025revolution}. Work on generating simulator code with LLMs currently concentrates on accelerators. SimulatorCoder lets an LLM agent generate a deep neural network (DNN) accelerator simulator from functional requirements in natural language, with a cycle error below 1\%~\cite{xia2026simulatorcoder}. DNN accelerator simulators have regular structures and are usually standalone programs that need not be embedded in another code base. For central processing unit (CPU) simulators, LLMs are mainly used to search for designs on top of the simulator; the simulator serves only as the back end of design space exploration (DSE) and is not modeled anew~\cite{tang2025chatdse,zhu2026chata2,gonzalez2026agentic}. As for modeling, the microarchitectural models of a CPU are far more complex. They must be embedded in an established simulator such as gem5~\cite{binkert2011gem5}. A model consists of a parameter file, a header file and an implementation file, and the class names, hook signatures and registration of the 3 files must correspond verbatim; one error fails the whole build. LLMs are prone to errors when they write such interfaces directly~\cite{yang2024sweagent,li2023apibank}. Moving simulator generation from accelerators to CPUs therefore requires a dedicated agent design.

To address this challenge, we present Arch2Sim (A2S), an agent framework that generates and evolves microarchitectural models in gem5 from design descriptions. A2S adopts interface-semantics decoupling (ISD): the mechanical layer generates the interface from templates, the LLM writes the semantics as mechanism code inside the interface, and a write--test--repair loop corrects errors. A2S supports two modes. The generation mode (GEN) turns a design description in natural language into a model that compiles and runs, and the evolution mode (EVO) starts from a model shipped with gem5 and iteratively improves performance, using the instructions per cycle (IPC) obtained from simulation as the score. Our contributions are as follows.

\begin{enumerate}
\item We propose A2S, which adopts ISD. The interface is generated from the slot table template, and the LLM, assisted by a domain knowledge card and the build and simulation tools of the mechanical layer, turns the design description into mechanism code and corrects errors in the \fl{Write--test--repair loop} and in repair sessions. The LLM is thereby able to generate CPU microarchitectural models inside an established cycle-level simulator.
\item We implement the two modes, generation and evolution, and run them in the 3 module domains of replacement policies, prefetchers and branch predictors.
\item We evaluate A2S. Of the 30 generated models, 21 are within 0.3\% of the native implementations and 16 of them are bit-exact. Evolution raises the geometric mean IPC of a basic design by 43.9\% in the replacement domain, surpassing the strongest native implementation of that domain. Compared with a general-purpose agent that uses the same model and receives only the task statement, A2S generates 6 of 6 modules while the general-purpose agent generates only 1.
\end{enumerate}

\section{Background and related work}\label{sec:background}

\subsection{Cycle-level simulators and microarchitectural models}\label{sec:background-sim}

A cycle-level simulator models the pipeline, the cache hierarchy, branch prediction and the memory system cycle by cycle, and it is an important tool of microarchitectural evaluation. gem5~\cite{binkert2011gem5} supports several instruction set architectures (ISAs) and is a cycle-level simulator widely used in academia; it is also the platform of this paper. Analytical models such as the Roofline model~\cite{williams2009roofline} are fast, but their level of abstraction is high, they can hardly represent the timing behavior of a specific mechanism, and their accuracy decreases as architectures grow more complex~\cite{xia2026simulatorcoder}. Sampling simulation~\cite{sherwood2002simpoint} and field-programmable gate array (FPGA) emulation~\cite{karandikar2018firesim} speed up the running of a simulator. Whichever method is used, the models inside the simulator must be written by people.

In gem5, a model is a SimObject that consists of a Python parameter file, a C++ header file and a C++ implementation file, and its behavior is written in the few hook functions it overrides. A set of conventions among the 3 files must be satisfied verbatim: the class name, the namespace, the path of the header file and the signatures of the hook functions must all correspond. These conventions are exactly where LLM modeling has difficulty. They are mechanical, and obeying them does not require an understanding of the design, yet LLMs are prone to errors when they write them directly~\cite{yang2024sweagent,li2023apibank}. The cost of an error is also high. When gem5 is built, the build system first runs all the parameter files and then compiles the C++ sources, so one faulty file fails the whole build, and the build log fills with errors unrelated to the faulty file.

\subsection{Related work}\label{sec:related}

\para{Performance prediction without a simulator.} LLMs have been used to give performance directly, for example to predict the cycle counts of dataflow accelerators~\cite{chang2025llmulator}, to estimate the performance of graphics processing unit (GPU) kernels~\cite{nguyennhat2024llmperf}, or to select sampling points and identify program bottlenecks for performance modeling~\cite{wang2026llm4perf,bolet2025parallelperf}. These methods produce numbers, not models that can run in a simulator.

\para{Design search on top of a simulator.} LLMs search for designs using the scores given by a simulator, as in ChatDSE, \mbox{Chat-A\textsuperscript{2}}, MicroEvo, gem5 Co-Pilot and ArchBot~\cite{tang2025chatdse,zhu2026chata2,xiong2026microevo,fu2025gem5copilot,wu2025archbot}. ArchAgent lets an agent write the policy code for cache replacement and prefetching and selects candidates by the simulation score~\cite{gonzalez2026agentic}. LLMs have also been used to test and analyze simulators~\cite{dakhama2023searchgem5,dakhama2025searchsys,evenmendoza2025searchsysarm,mhapsekar2026cachemind}. In these works, the models inside the simulator are still written by hand.

\para{Generation of models and simulators.} SimulatorCoder generates DNN accelerator simulators from functional requirements in natural language~\cite{xia2026simulatorcoder}. ChipModeler, RefEvo, DevGen and PELSE generate hardware reference models, device models and peripheral models, with correctness judged by a testbench, by comparison with the specification, by execution feedback or by evidence from symbolic execution~\cite{ye2026chipmodeler,zhang2026refevo,wang2026devgen,wu2026pelse}. AutoPerf builds cycle-level CPU performance models from RTL; a model is written in a dedicated intermediate representation and executed by a runtime inside gem5~\cite{wang2027autoperf}. Two lessons have been learned in general-purpose simulation: a model that runs must still be checked for correctness, and simulation models lack the references that testing needs~\cite{frydenlund2024modelerinbox,carreiramunich2024devscopilot,fachada2026odd,kulshreshtha2026metamorphic}. The practice there therefore does not let the LLM write model files directly; the LLM translates between modeling tools, or expresses modeling intent through tools that carry type information~\cite{giabbanelli2025translators,hummel2026amigo}. These works generate accelerator simulators, hardware reference models and performance models built from RTL. None of them yet generates a microarchitectural module of an established cycle-level simulator from a design description, so the generation of CPU simulator modules remains difficult.

\section{Arch2Sim}\label{sec:method}

\subsection{Overview}\label{sec:overview}

\begin{figure}[tbp]
\centering
\includegraphics[width=\textwidth]{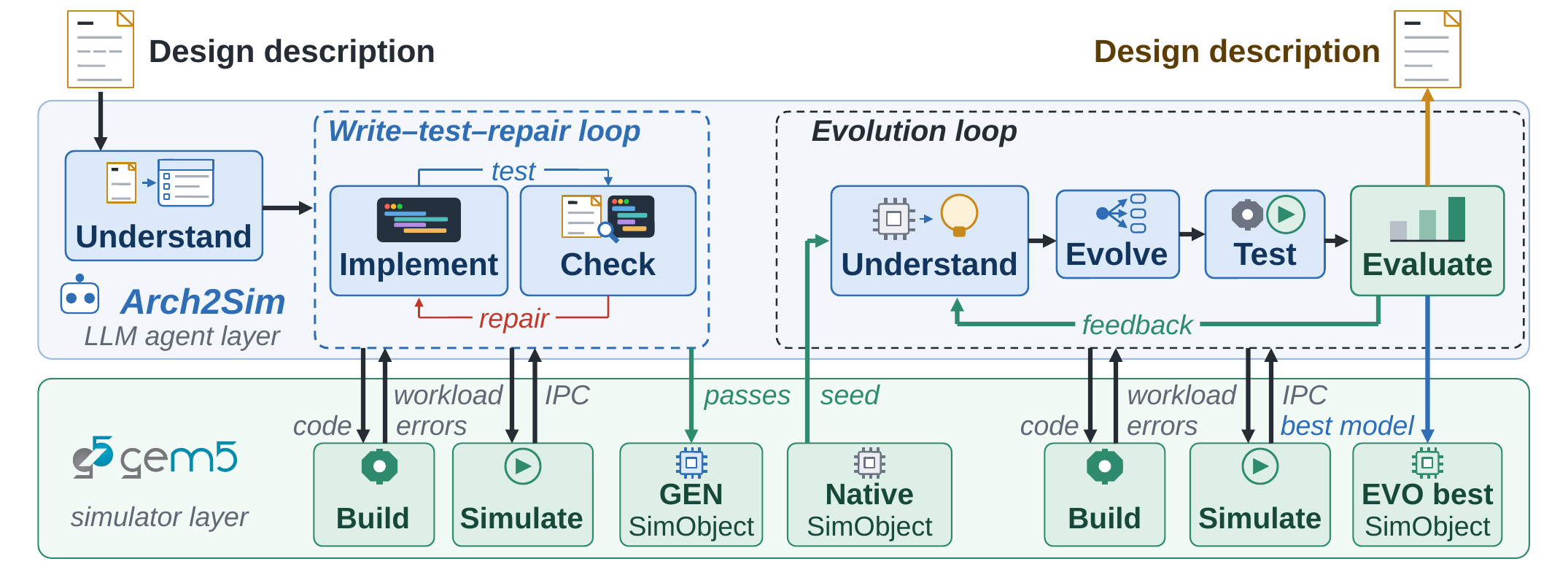}
\caption{Structure of A2S. The upper layer holds the design descriptions, the middle layer is A2S, with the \fl{Write--test--repair loop} of GEN on the left and the \fl{Evolution loop} of EVO on the right, and the lower layer is gem5. The dashed boxes mark the 2 loops, and the labels on the connectors name what passes between the steps}\label{fig:overview}
\end{figure}

A2S runs on top of gem5. Fig.~\ref{fig:overview} shows its structure in 3 layers. The top layer holds the design descriptions: a design description describes a microarchitectural design with natural language, state tables, formulas and architectural invariants. The middle layer, labeled Arch2Sim in the figure, is A2S itself; it is called the LLM agent layer. The bottom layer, labeled gem5, is the simulator, which compiles, runs and measures the models.

A2S has 2 modes, each with its own input and output. The left half is GEN. Its input is a design description, and its output is the \fl{GEN SimObject}, a model that stays in gem5 and can be compiled and run. The right half is EVO. Its input is the \fl{Native SimObject} shipped with gem5, called the seed in the figure, and its output is the \fl{EVO best SimObject}, the best model found by the iterations, together with the design description that the LLM writes for it. The 2 modes differ in where they start. GEN starts from a design and builds the model from nothing. EVO starts from an existing model and reuses its interface as is.

Both modes follow the same division of labor, namely ISD. A model consists of an interface and semantics: the interface is generated by the mechanical layer, and the semantics are written by the LLM. Fig.~\ref{fig:overview} marks the steps by color. The LLM does the blue boxes \fl{Understand}, \fl{Implement}, \fl{Check} and \fl{Evolve}, which require an understanding of the design. The green boxes involve no LLM: \fl{Evaluate} is done by the mechanical layer, and \fl{Build} and \fl{Simulate} by gem5. \fl{Test} is done by the mechanical layer as well (Sect.~\ref{sec:evo}). Section~\ref{sec:isd} explains ISD, and Sects.~\ref{sec:gen} and~\ref{sec:evo} give the complete flow of the 2 modes.

\subsection{Interface-semantics decoupling}\label{sec:isd}

ISD splits a model into two parts, the interface and the semantics. The interface is the part through which the model attaches to the simulator, and it is generated by the mechanical layer. The semantics are the microarchitectural behavior described by the design description, and they are written by the LLM as mechanism code. The intermediate representation of the interface is a slot table, which lists the parameters, switches, hooks, members and exported symbols of the model. The slot table is small enough for the LLM to give in one pass. Each domain has one domain knowledge card, which states the hook conventions and the build-time registration of the domain in gem5 v25 and lists the mistakes most easily made in the domain, such as the const qualifier of a hook function and the way the parameter file is written. Hooks can only be taken from a closed set of the domain, and the 3 domains go through the same flow.

\para{a) Validation and rendering.} \fl{Validate} checks the types and names in the slot table and whether the hooks are within the set allowed for the domain. \fl{Freeze interface} renders the slot table into the Python parameter file and the C++ header file with templates. The class name, the namespace and the header path are given by the same template. The conventions that must match verbatim among the 3 files therefore never appear in the output of the LLM, and an interface error cannot be expressed at rendering time.

\para{b) Freezing.} The rendered interface is frozen. One copy goes to \fl{Implement} and one goes to the \fl{Source files} of gem5. The interface is no longer changed during implementation; only when a build error clearly points to the header file does the agent apply a minimal patch to it. The candidates of EVO do not pass through this step. Their interface follows the code of \fl{Parent}, and the hook signatures and parameter declarations are copied from it.

\para{c) Why this division of labor.} With this division, the interface is \emph{checkable}: the slot table is validated before rendering, and the hooks come from a closed set. The model is \emph{buildable}: the 3 files are generated from the same template, and the LLM never touches the build system of gem5. The semantics are \emph{correctable}: the mechanism code requires an understanding of the design, so this part is left to the LLM, which each time receives real build errors or simulation statistics.

\subsection{The GEN flow}\label{sec:gen}

\begin{figure}[tbp]
\centering
\includegraphics[width=\textwidth]{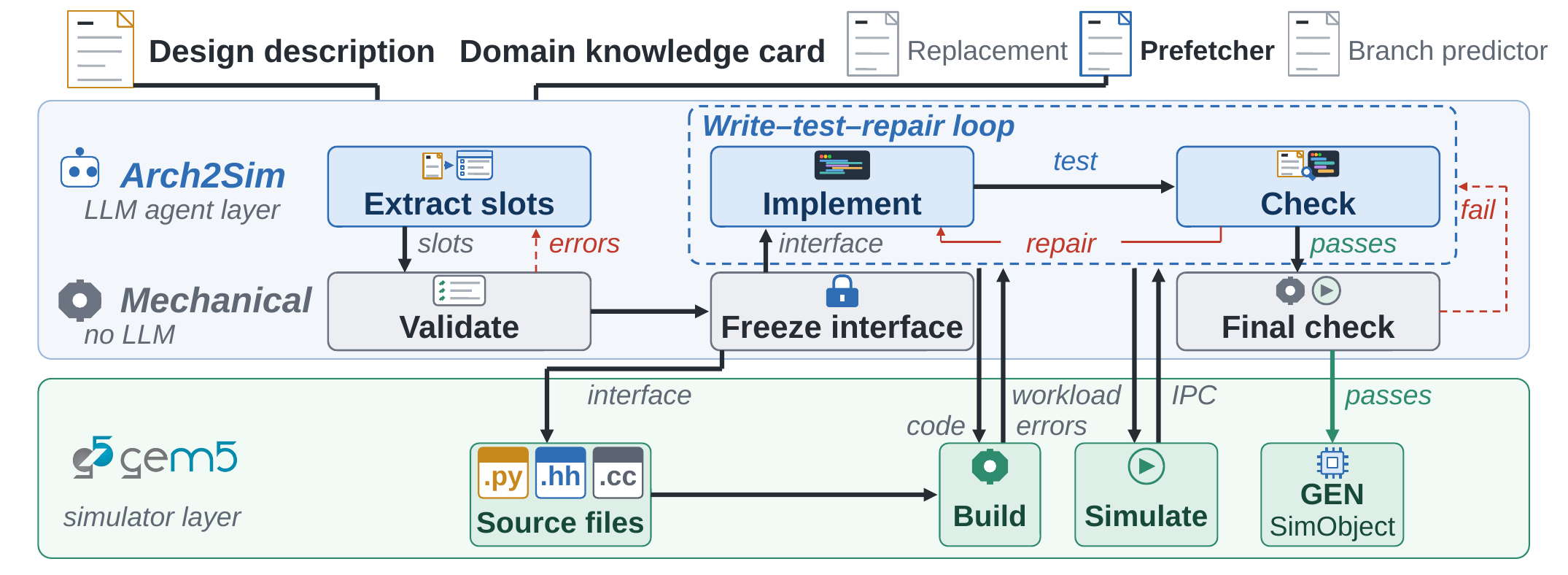}
\caption{The flow of GEN. The upper row holds the steps done by the LLM and the lower row the steps that involve no LLM; blue boxes are done by the LLM, gray boxes by the mechanical layer and green boxes by gem5. The dashed box is the \fl{Write--test--repair loop}, the red lines return errors to an earlier step, and the labels on the connectors name what passes between the steps}\label{fig:gen}
\end{figure}

Fig.~\ref{fig:gen} gives the complete flow of GEN, which expands the left half of Fig.~\ref{fig:overview}: the inputs are at the top, A2S is in the middle and gem5 is at the bottom. The upper row is labeled LLM agent layer and holds the 3 steps done by the LLM, \fl{Extract slots}, \fl{Implement} and \fl{Check}. The lower row is labeled Mechanical and holds the 3 steps that involve no LLM, \fl{Validate}, \fl{Freeze interface} and \fl{Final check}. The 2 boxes of a column are connected directly, and the flow alternates between the 2 rows. GEN has two inputs. One is the design description, which describes the microarchitectural semantics with natural language, state tables, formulas and architectural invariants, and is the only source of requirements. The other is the domain knowledge card of the domain in use.

\para{a) Extract slots.} The LLM reads the design description and the domain knowledge card, extracts a slot table and passes it along \fl{slots} to \fl{Validate}.

\para{b) Validate and freeze interface.} If \fl{Validate} fails, the error returns along the red dashed line to \fl{Extract slots} and a new table is extracted, at most 3 times. After it passes, \fl{Freeze interface} renders the parameter file and the header file from templates and freezes the interface.

\para{c) Implement and check.} The remaining 2 boxes form the \fl{Write--test--repair loop}, the blue dashed box in Fig.~\ref{fig:gen}. The loop is driven by a coding agent, a general-purpose LLM for programming, whose task is the design description and the frozen interface. In \fl{Implement}, the agent uses tools to consult the source code of gem5 and the domain knowledge card, reads, writes and patches files, writes the code of the model, and then calls \fl{Build} to compile the code into gem5. Build errors return along \fl{errors}, and the agent revises the code accordingly until it compiles. The code then passes along \fl{test} to \fl{Check}. \fl{Check} calls \fl{Simulate} to run the workloads and compares the implementation with the design description. The comparison is done by a \texttt{verify} tool, which lets the LLM check the states, formulas, event semantics and boundary conditions of the code and list the mismatches. The \texttt{verify} tool only helps the agent find problems; it is not the criterion for acceptance.

\para{d) Build and Simulate.} The exchange between the loop and gem5 is carried out by 2 tools of the mechanical layer. \fl{Build} installs the module, updates the build script and runs scons, extracts the lines that report errors from the build output, and uninstalls the module when it fails the build. Before installation, \fl{Build} checks the import lines of the parameter file so that a faulty parameter file does not abort the whole build. \fl{Simulate} runs the workloads and reads the IPC and the key statistic of each domain from the statistics file of gem5; when a prefetcher issues no prefetch during a simulation, \fl{Simulate} gives a hint. The LLM therefore does not need to know the build system of gem5.

\para{e) Final check.} After \fl{Check} passes, the flow enters \fl{Final check} along \fl{passes}. The driver compiles the module once more and runs a smoke simulation; this step does not use the judgment of the LLM. If it passes, the model stays in gem5 as the \fl{GEN SimObject}. If it fails, the flow returns along \fl{fail} to the loop, and the driver opens a new repair session with the error of the failure and the current code; there are at most 3 such sessions.

The mechanical layer applies 3 more rules to the loop. When the agent has not written code for several turns, it is reminded to write code immediately. When the conversation becomes too long, earlier tool returns are compressed into one-line summaries. When the build and the simulation have both passed and the agent keeps calling tools, it is prompted to finish.

GEN guarantees that the model it produces compiles and runs in gem5. Whether the model implements all the mechanisms in the design description is judged by the per-workload comparison outside the flow, and the result of the comparison does not flow back into generation.

\subsection{The EVO flow}\label{sec:evo}

\begin{figure}[tbp]
\centering
\includegraphics[width=\textwidth]{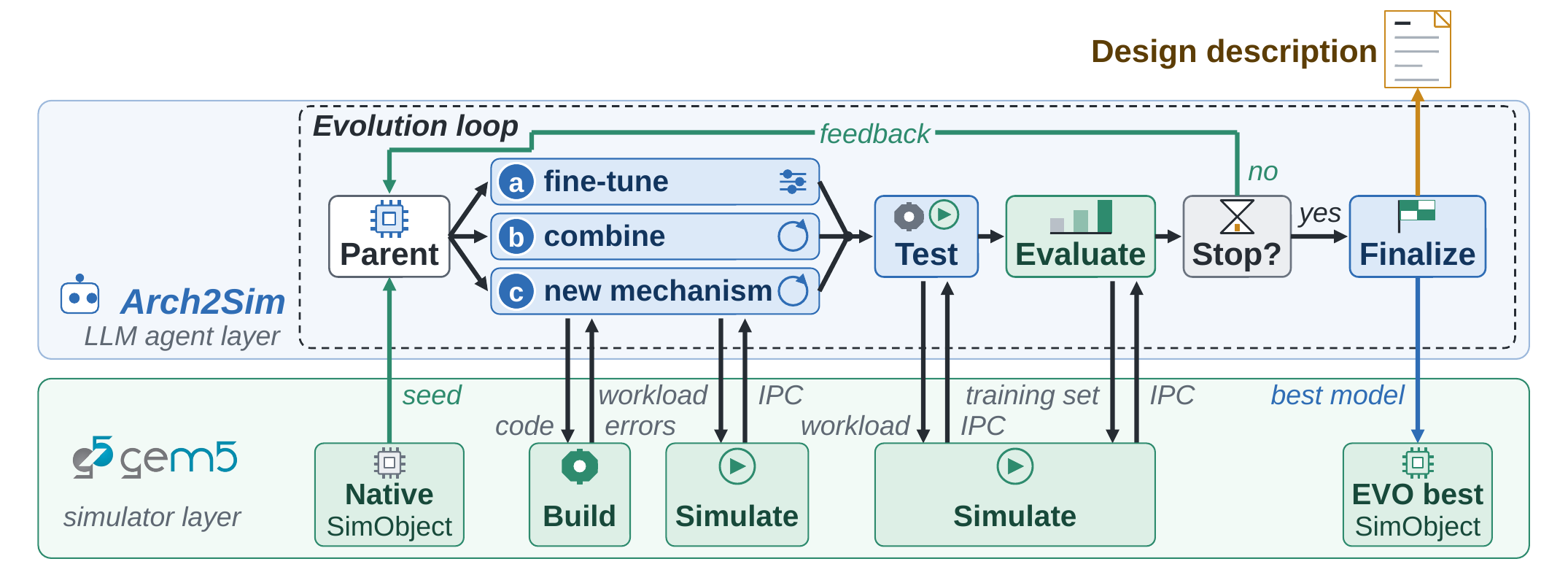}
\caption{The flow of EVO. The dashed box is the \fl{Evolution loop}: \fl{Parent} splits into the 3 candidates a, b and c, which pass \fl{Test} and \fl{Evaluate} before \fl{Stop?} decides whether to iterate. The slider icon marks \fl{fine-tune}, which only adjusts parameters, and the small circular arrow marks the \fl{Write--test--repair loop} of \fl{combine} and of \fl{new mechanism}. The labels on the connectors name what passes between the steps}\label{fig:evo}
\end{figure}

Fig.~\ref{fig:evo} gives the complete flow of EVO, which expands \fl{Evolve} in the right half of Fig.~\ref{fig:overview}. EVO starts from a model shipped with gem5. The model enters the \fl{Evolution loop} along \fl{seed} and becomes \fl{Parent} of the first iteration; it is called the seed below. Evolution iterates as a $(1+\lambda)$ elite evolution with $\lambda=3$: in each iteration, one \fl{Parent} generates 3 candidates, their fitness is the geometric mean IPC on the training workloads, and the best model found so far is always kept. Before entering the loop, the seed is evaluated once on the training workloads as the baseline of later comparisons.

\para{a) Parent and the task brief.} \fl{Parent} is the current design to be improved in an iteration. In the first iteration, \fl{Parent} is the seed. In the following iterations, \fl{Parent} is the current best candidate with probability 0.6 and otherwise a random one among the first 3 valid candidates, so that the candidates do not all concentrate on the same design. The mechanical layer assembles the information to be given to the LLM in an iteration into a task brief with 3 parts. The first is the IPC of \fl{Parent}, the seed and the current best on every workload. The second is the workloads on which \fl{Parent} is weakest, found by the diagnostic metric of the domain. The third is the change that each earlier valid modification brought on every workload, the record of recent attempts, and the diagnosis of the candidates invalidated in the previous iteration.

\para{b) Three paths.} \fl{Parent} splits into 3 candidates, a, b and c, which are generated in parallel and share the task brief as their input. The LLM first gives a list of mechanisms of the candidate, stating the mechanisms of \fl{Parent} that must be kept and the changes of the iteration, and then writes the implementation according to the list. The 3 paths differ in emphasis. Path a is \fl{fine-tune}, which only adjusts one parameter, threshold or update timing; it is written by the LLM in one pass, rewritten at most once, and does not enter the loop. The slider icon in the figure stands for adjusting parameters only. Path b is \fl{combine}, which combines mechanisms that have been verified to be effective. Path c is \fl{new mechanism}, which introduces a mechanism that \fl{Parent} does not have. Paths b and c each go through one \fl{Write--test--repair loop}, which is the small circular arrow in the figure, and they use \fl{Build} and \fl{Simulate} of gem5 in the same way as the loop of GEN.

The improvement target is assigned to the 3 paths in every iteration and written in the task brief. Before evolution has any valid candidate, the targets of a, b and c are, in turn, the training workloads with the worst, the second worst and the third worst diagnostic metric of the domain; each path improves its assigned workload first while not letting the other workloads regress noticeably. Once valid candidates exist, the target of c changes to a combination task: 2 positive mechanisms that belong to different candidates are picked from the record of earlier valid modifications and combined into one design. The targets of a and b remain the worst and the second worst workloads.

\para{c) Test and Evaluate.} After the 3 candidates merge, they first pass \fl{Test} and then \fl{Evaluate}, and the 2 steps share the same \fl{Simulate} at the bottom of Fig.~\ref{fig:evo}. In \fl{Test}, the mechanical layer compiles a candidate, runs it for 10{,}000 instructions and checks that it behaves normally, for example that a prefetcher actually issues prefetches. A candidate that fails is invalidated and its reason for failure is recorded. \fl{Evaluate} runs the candidates on all the training workloads, which is \fl{training set} on the connector. A candidate is invalidated if any workload does not run to completion or if its IPC falls below half that of the seed. Otherwise the geometric mean of its IPC over the workloads is its fitness, and a candidate whose fitness exceeds the current best becomes the new best.

\para{d) Stop and Finalize.} At the end of each iteration, \fl{Stop?} decides whether to stop. When the number of iterations reaches the limit, or when there has been no improvement for several consecutive iterations, the flow enters \fl{Finalize} along \fl{yes}. Otherwise, the fitness values and the diagnoses of the invalidated candidates return along \fl{feedback} to \fl{Parent}, and the next iteration begins. \fl{Finalize} renames the best candidate, compiles it again and installs it back into gem5, and the best model becomes the \fl{EVO best SimObject} along \fl{best model}. The LLM then reads the code of the best model and writes its design description, the output at the upper right of Fig.~\ref{fig:evo}.

EVO handles the interface differently from GEN. EVO does not pass through \fl{Extract slots} or \fl{Freeze interface} and does not use a domain knowledge card. In the loops of b and c there is no design description to compare against, so the check only includes compilation and a smoke simulation.

\section{Evaluation}\label{sec:eval}

\subsection{Experimental setup}\label{sec:setup}

\begin{table}[tbp]
\caption{gem5 configuration}\label{tab:gem5}%
\tablebodyfont
\begin{tabular*}{\textwidth}{@{\extracolsep\fill}p{0.27\textwidth}p{0.67\textwidth}@{}}
\toprule
Item & Configuration \\
\midrule
Simulator & gem5 v25.0.0.1, syscall emulation (SE) mode \\
Processor & Single-core RISC-V out-of-order CPU, 2 GHz \\
L1 instruction cache (L1I) and data cache (L1D) & 32 KB each, 2 ways, 2-cycle latency \\
L2 cache & 64 KB, 8 ways, 20-cycle latency, last-level cache \\
Cache line & 64 B \\
Memory & DDR3-1600, 2 GB \\
Attachment of the modules & Replacement policies are attached to L2, prefetchers to L1D, and branch predictors occupy the branch prediction slot of the CPU \\
Instruction limit & 10 million (5 million in the calibration experiment of Sect.~\ref{sec:setup}) \\
\botrule
\end{tabular*}
\end{table}

\para{a) Targets, workloads and metrics.} We implemented A2S on gem5 v25.0.0.1 and completed all the experiments with it; Table~\ref{tab:gem5} gives the main configuration of the simulator. The workloads are 40 RISC-V microbenchmarks taken from Extremely Simple Microbenchmarks~\cite{nowatzki2015microbench}, compiled with the RISC-V cross toolchain gcc-riscv64 13.3 and divided by purpose into 4 classes, shown in Table~\ref{tab:workloads}. The targets are the 30 modules shipped with gem5: 12 replacement policies, 14 prefetchers and 4 branch predictors. The fidelity of a generated model is reported as the ratio of its IPC to that of the native implementation on the sensitive workload set. A model is called bit-exact when the IPC of the 3 workloads is equal value by value. gem5 is deterministic under the same configuration, so equal values mean the same execution trace. The remaining modules are classed into 4 grades by the ratio of their geometric mean IPC. A model is near bit-exact when the ratio differs from 1 by at most 0.3\%, a favorable divergence when the ratio is more than 0.3\% above 1, a small error when the ratio is 0.3\% to 5\% below 1, and a gap when the ratio is more than 5\% below 1. A module has no reference when the native implementation cannot run on our platform.

\begin{table}[tbp]
\caption{Workloads}\label{tab:workloads}%
\tablebodyfont
\begin{tabular*}{\textwidth}{@{\extracolsep\fill}p{0.2\textwidth}p{0.09\textwidth}p{0.62\textwidth}@{}}
\toprule
Class & Count & Contents \\
\midrule
Control flow & 12 & Branches (CCa, CCe, CCh and 3 more), functions with loops (CF1), recursion and merge sort (CRd, CRf, CRm), switch statements (CS1, CS3) \\
Data-parallel loops & 5 & Double-precision and floating-point arithmetic, trigonometric functions, type conversion (DP1d, DP1f, etc.) \\
Instruction execution & 5 & Dependent chains and independent instructions (ED1, EF, EI, EM1, EM5) \\
Memory access & 18 & Linked-list traversal (MD, the ML2 series, MM, etc.), conflict misses (MC, MCS), multi-stream access (MI, MIM, MIM2), repeated stores (STL2, STL2b, STc), instruction cache misses (MIP), etc. \\
\botrule
\end{tabular*}
\end{table}

\para{b) LLMs and baselines.} Unless stated otherwise in Sects.~\ref{sec:models} and~\ref{sec:baseline}, the experiments used glm-5.3-flash as the LLM, with thinking mode disabled. During generation and evolution, the source files of the native implementations were unreadable to the agent, and there was no human intervention; the models therefore come entirely from generation. Section~\ref{sec:models} uses 2 other LLMs, DeepSeek-V4.1-Flash (DeepSeek below) and Qwen3.6-35B (Qwen below); Qwen is used in its 4-bit quantized version, and both models are served locally through vLLM under the same protocol. The general-purpose agent baseline of Sect.~\ref{sec:baseline} is mini-swe-agent v2.4.6, which uses the same model and the same evaluation as A2S and has only one main loop and a bash tool. The baseline receives only one system prompt, which states the task: the task itself, how the repository holds and compiles modules, the configuration file of the evaluation platform and the command that runs a simulation, and the rules and the budget. The flow, the interface contract, the domain knowledge cards, the tools and the repair sessions of A2S are not given to the baseline. To generate one module, the first session of A2S has at most 45 steps, 80 for TAGE, and up to 3 further repair sessions; the baseline has one session of at most 60 steps and 3 hours. In one evolution, A2S iterates at most 3 rounds of 3 candidates, and the \fl{Write--test--repair loop} of the \fl{combine} and of the \fl{new mechanism} candidate has at most 20 rounds; the baseline has one session of at most 60 steps and 2 hours. In terms of LLM calls, the 2 groups have a similar budget in one evolution, 35 to 94 calls for A2S and 46 to 60 for the baseline. The baseline runs in a sandbox in which the source files of the native implementations and the source code, the prompts and the design documents of A2S are unreadable to it. An audit of the session records found that no material of A2S appeared in the text the baseline read and that the baseline ran no network command. 2 sessions listed the directory above the repository, which holds only the repository in the sandbox.

\begin{figure}[tbp]
\centering
\infig{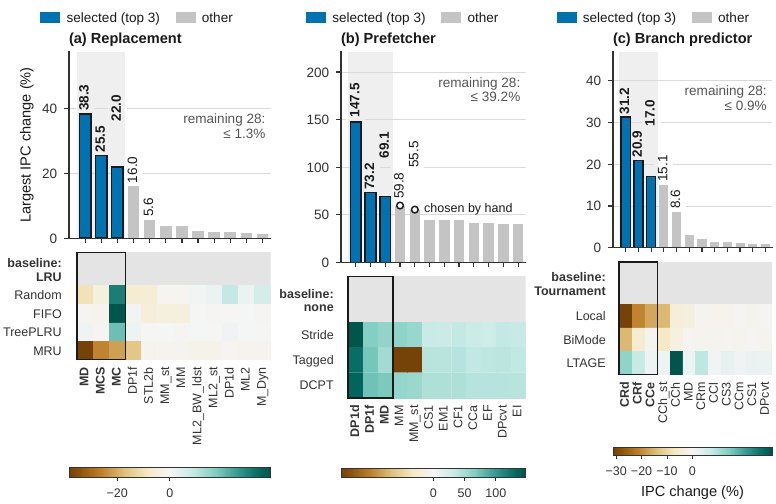}
\caption{Sensitivity of the workloads to a change of the module in the 3 domains: (a) replacement, (b) prefetcher, (c) branch predictor. The height of a bar is the largest IPC change of a workload when any variant of the domain is swapped in, and the dark bars are the selected sensitive workload set. The heatmap under the bars gives the IPC change of the same workload with each variant swapped in: the first row is the baseline module, each row below it one variant. Open circles mark the workloads selected by hand before the calibration}\label{fig:sens}
\end{figure}

\para{c) References.} The generated models are compared with the native implementations of gem5. The evolved models are compared with the strongest native module of each domain and, as a control, with evolutions from stronger designs as seeds (Sect.~\ref{sec:evoeval}).

\para{d) Calibration of the sensitive workloads.} The evaluation in Sect.~\ref{sec:eval} is done outside the flow of A2S, and its results do not flow back into generation or evolution. Comparing a generated model with the native implementation requires first confirming that the workloads can tell the two apart. If a workload does not react to a change of the module, a wrong implementation cannot be detected on it. We therefore select a sensitive workload set for each domain. The calibration is done as follows. Each domain has one fixed baseline module: LRU (least recently used) for replacement policies, no prefetcher for prefetchers and Tournament for branch predictors. The baseline is swapped for other modules of the domain, called variants below: 4 in the replacement domain and 3 each in the prefetcher and the branch predictor domain. For every variant that is swapped in, the IPC change of all 40 workloads against the baseline is measured. Fig.~\ref{fig:sens} shows the result of the calibration; (a), (b) and (c) are the replacement, prefetcher and branch predictor domains in turn, each with the 12 most sensitive workloads, ordered by sensitivity from left to right.

The sensitivity of a workload is defined as the largest IPC change caused by swapping in any variant, which is the height of its bar. The heatmap under the bars gives the IPC change of the same workload under each variant in turn, one row per variant; green marks a rise in the IPC and brown a fall. The height of a bar is therefore the largest absolute value in the column of the heatmap directly below it. The 3 dark bars on the shaded background are the selected sensitive workload set: the 3 most sensitive workloads of each domain.

The sensitive workload set of the replacement domain is MD, MCS and MC, with sensitivities of 38.3\%, 25.5\% and 22.0\%. That of the prefetcher domain is DP1d, DP1f and MD, with sensitivities of 147.5\%, 73.2\% and 69.1\%. That of the branch predictor domain is CRd, CRf and CCe, with sensitivities of 31.2\%, 20.9\% and 17.0\%. The sensitivities of the remaining 28 workloads are at most 1.3\%, 39.2\% and 0.9\% in the 3 domains. The sensitive workloads of the 3 domains hardly overlap; only MD belongs to both the replacement and the prefetcher domain.

The calibration corrected the prefetcher workload set we had selected by hand. MM and MM\_st, marked by open circles in Fig.~\ref{fig:sens}(b), are the 2 workloads selected by hand; they rank only fourth and fifth, with sensitivities of 59.8\% and 55.5\%. The heatmap shows that on these 2 workloads the IPC rises by 54\% to 60\% when the Stride or the DCPT prefetcher is swapped in, and falls by 6.5\% when the Tagged prefetcher is. They are sensitive to the type of the prefetcher but not to its quality. The choice of the workload set directly affects the conclusion. The generated model of the ISB prefetcher is bit-exact with the native implementation on the workload set selected by hand; on the calibrated set, its IPC on MD is only 72.5\% of the native implementation (Sect.~\ref{sec:fidelity}).

\para{e) Evaluation rules.} The evaluation follows 3 rules. When a generated model is compared with the native implementation, the IPC and the key statistic of the domain are compared workload by workload on the calibrated sensitive workloads; the key statistic is the L2 hit rate, the prefetch accuracy and the branch prediction accuracy in the 3 domains. For a design without a native implementation, the mechanism statistics named in its specification are checked (Sects.~\ref{sec:sppam} and~\ref{sec:bullseye}). For the results of evolution, the models are re-tested on all workloads other than the training ones (Sect.~\ref{sec:evoeval}).

\subsection{Fidelity of the generated models}\label{sec:fidelity}

\begin{figure}[tbp]
\centering
\infig{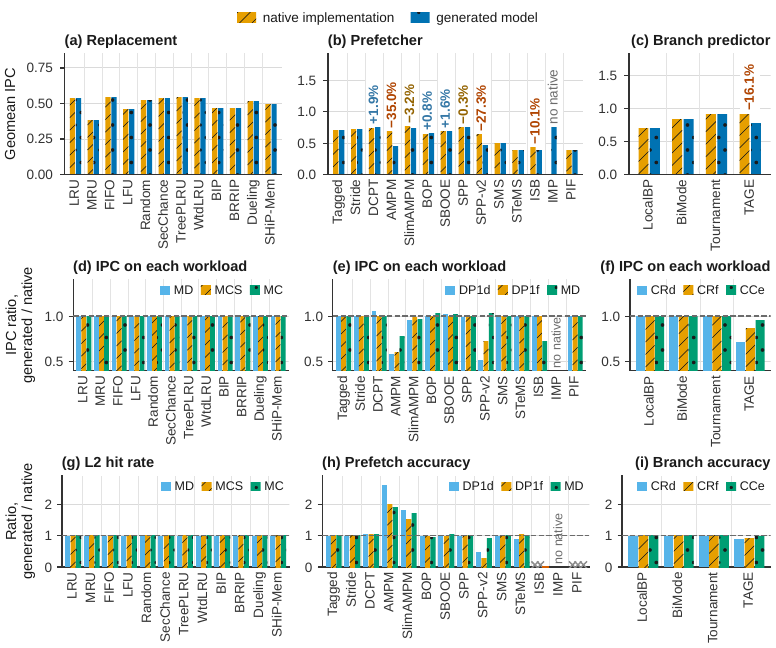}
\caption{Comparison of the generated models with the native implementations: (a) to (c) geometric mean IPC on the sensitive workload set, each module a pair of bars, orange with dark hatch lines for the native implementation and blue with dark dots for the generated model; (d) to (i) the generated model as a ratio to the native implementation on each sensitive workload, the IPC in (d) to (f) and the key statistic of the domain in (g) to (i), the 3 bars of a module being its 3 sensitive workloads in the colour and hatch of the legend, and the dashed line marking equal values. A grey cross marks a ratio that is undefined and a short red mark a ratio of 0}\label{fig:fidelity}
\end{figure}

\begin{table}[p]
\caption{Agreement of the generated models with the native implementations (number of modules)}\label{tab:agree}%
\tablebodyfont
\setlength{\tabcolsep}{4pt}
\begin{tabular*}{\textwidth}{@{\extracolsep\fill}lrrrrrrr@{}}
\toprule
Domain & Modules & \begin{tabular}[b]{@{}r@{}}Bit-\\exact\end{tabular} & \begin{tabular}[b]{@{}r@{}}Near\\bit-exact\end{tabular} & \begin{tabular}[b]{@{}r@{}}Favorable\\divergence\end{tabular} & \begin{tabular}[b]{@{}r@{}}Small\\error\end{tabular} & Gap & \begin{tabular}[b]{@{}r@{}}No\\reference\end{tabular} \\
\midrule
Replacement & 12 & 12 & -- & -- & -- & -- & -- \\
Prefetcher & 14 & 3 & 3 & 3 & 1 & 3 & 1 \\
Branch predictor & 4 & 1 & 2 & -- & -- & 1 & -- \\
Total & 30 & 16 & 5 & 3 & 1 & 4 & 1 \\
\botrule
\end{tabular*}
\end{table}

This section examines whether the models generated by GEN agree with the native implementations. We generated the 30 modules one by one, taking each design description from the natural-language description of the native implementation in gem5, without pseudo-code. Fig.~\ref{fig:fidelity} compares them module by module, in one column per domain. (a) to (c) are the geometric mean IPC over the 3 sensitive workloads, where each module has a pair of bars, orange with hatch lines for the native implementation and blue with dots for the generated model, and the relative difference of the IPC is printed where it exceeds 0.1\%. (d) to (f) are the IPC on each sensitive workload and (g) to (i) the key statistic of the domain on each sensitive workload, both drawn as the ratio of the generated model to the native implementation. A module has 3 bars, one for each of its sensitive workloads, in colours that the legend of the panel assigns to the workloads; a bar that reaches the dashed line means that the generated model equals the native implementation, and the distance from the line to the top of a bar is the size of the deviation. Table~\ref{tab:agree} summarizes the degree of agreement by domain. Of the 30 modules, 16 are bit-exact with the native implementation and 5 more differ from it by less than 0.3\% in geometric mean IPC, 21 in total. Of the remaining 9 modules, 3 have a generated model faster than the native implementation, 1 slightly slower, 4 with a clear gap from the native implementation, and 1 without a reference.

\para{a) Results of each domain.} Fig.~\ref{fig:fidelity}(a) shows the replacement domain. All 12 modules are bit-exact, including Dueling and SHiP-Mem, whose implementations are more complex; their L2 hit rates are also equal value by value to those of the native implementations. Fig.~\ref{fig:fidelity}(b) shows the prefetcher domain. Tagged, SMS and PIF are bit-exact. Stride, STeMS and SPP are near bit-exact, with ratios between 0.997 and 1.0001. DCPT, SBOOE and BOP are 0.8\% to 1.9\% faster than the native implementations. The ratio of SlimAMPM is 0.968. AMPM, SPP-v2 and ISB have a gap, with ratios of 0.650, 0.727 and 0.899. Fig.~\ref{fig:fidelity}(c) shows the branch predictor domain. BiMode is bit-exact, and LocalBP and Tournament are near bit-exact. TAGE has a gap: the branch prediction accuracy of its generated model on CRd is 0.873 against 0.990 for the native implementation, and its IPC ratio is 0.839.

\para{b) Deviations of the statistic and the IPC.} For the bit-exact modules, the key statistic of the domain is also equal value by value to that of the native implementation; in Fig.~\ref{fig:fidelity}(g) to (i) the tops of their bars all lie on the dashed line. For the modules with a gap, both deviate, and the 4 modules with a gap deviate in different ways. AMPM shows that a single statistic can mislead. Its generated model issues only 15\% to 20\% of the prefetches of the native implementation, so its prefetch accuracy is about twice that of the native implementation. But its useful prefetches are only 30\% to 50\% as many as those of the native implementation, and its IPC is only 0.650 times that of the native implementation. The generated model of SPP-v2 is within 3\% of the native implementation on one workload and reaches only 0.51 and 0.73 of the native implementation on the other 2. The generated model of ISB issues no prefetch on any of the 3 workloads. The native implementation also issues only useless prefetches on DP1d and DP1f, so the IPC of the two is equal or differs by only 0.1\% on these two workloads. On MD, the native implementation has 3,043 useful prefetches, and the IPC of the generated model is only 0.725 of the native implementation.

\para{c) The module without a reference.} The Indirect Memory prefetcher has no reference because the native implementation shipped with gem5 crashes on our platform, while the generated version runs. The generated model of the PIF prefetcher is bit-exact with the native implementation, but neither issues a prefetch on any of the 3 workloads. We repeated the comparison with the prefetcher attached to L1D, L2 and L1I and obtained the same result. We therefore judge this to be a defect of the upstream implementation in this version, which the generated model faithfully reproduces.

\subsection{Reproduction of SPPAM}\label{sec:sppam}

Section~\ref{sec:fidelity} takes the modules shipped with gem5 as its targets, with the design descriptions taken from the descriptions of the native implementations. This section examines whether GEN can generate an advanced design from a design description compiled from the papers, and whether the mechanisms of the design work. We chose 2 published designs, the SPPAM prefetcher and the Bullseye branch predictor. They belong to 2 domains, and this section and Sect.~\ref{sec:bullseye} discuss them separately. Neither has a native implementation in gem5, so it cannot be compared with a native implementation; we instead check the mechanism statistics named in the specification. The design descriptions were written by hand from the papers, with the parameters copied verbatim, and the choices made where the papers are unclear are stated in the document. The evaluation covers all 40 workloads, with the prefetcher attached to L1D and to L2.

\begin{figure}[tbp]
\centering
\infig{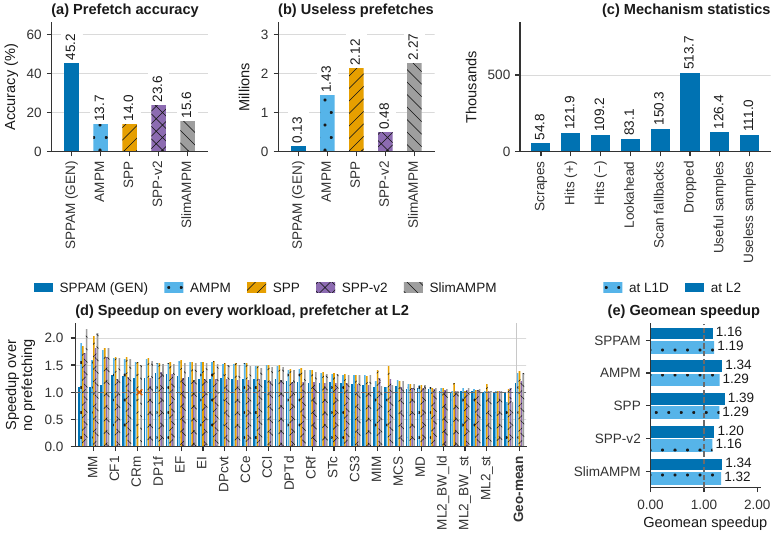}
\caption{Comparison of the generated SPPAM with the native prefetchers: (a) prefetch accuracy and (b) useless prefetches over the 40 workloads; (c) mechanism statistics named in the specification, summed over the 40 workloads; (d) speedup over no prefetching on each workload, one colour and hatch per prefetcher, with the prefetcher attached to L2, the rightmost group being the geometric mean; (e) geometric mean speedup with the prefetcher attached to L1D and to L2}\label{fig:sppam}
\end{figure}

Fig.~\ref{fig:sppam} gives the results of SPPAM. (a) and (b) show the prefetch quality of SPPAM and of 4 native prefetchers, (c) shows the mechanism statistics of SPPAM, and (d) and (e) show the speedup of SPPAM over no prefetching.

\para{a) Prefetch quality.} Fig.~\ref{fig:sppam}(a) and (b) are summed over the 40 workloads. The prefetch accuracy of SPPAM is 45.2\%, against 13.7\% to 23.6\% for AMPM, SPP, SPP-v2 and SlimAMPM. SPPAM issues 0.13M useless prefetches, against 1.43M for AMPM, 2.12M for SPP, 0.48M for SPP-v2 and 2.27M for SlimAMPM.

\para{b) Mechanism statistics.} Fig.~\ref{fig:sppam}(c) shows the mechanism statistics of SPPAM. The specification names 8 mechanism statistics, and their cumulative values over the 40 workloads are all nonzero. Scrapes occur 55 thousand times, hits of the positive and the negative pattern 122 thousand and 109 thousand times, lookahead steps 83 thousand times, scan fallbacks 150 thousand times and dropped accesses 514 thousand times, with 126 thousand useful and 111 thousand useless samples. The 4 mechanism lines, learning, lookahead, scanning and throttling, each have an independent count, and their effect shows in the prefetch quality.

\para{c) Speedup.} The 3 panels above show that the mechanisms of SPPAM are at work. This paragraph answers another question, namely how much the generated SPPAM gains as a prefetcher on our platform. In Fig.~\ref{fig:sppam}(d) the prefetcher is attached to L2; each workload has a group of 5 bars, one per prefetcher in its color, and the rightmost group is the geometric mean. The geometric mean speedup of SPPAM is 1.16, below the 1.34 of AMPM and SlimAMPM and the 1.39 of SPP. Its high prefetch accuracy does not carry over to the speedup: summed over the 40 workloads, SPPAM issues 0.25M prefetches, about one tenth of SlimAMPM, so its useful prefetches are also the fewest, and it reduces the L2 misses by 13.5\%, against 41.7\% for SPP and 50.7\% for SlimAMPM. The speedup follows the misses removed rather than the accuracy, and AMPM, SPP and SlimAMPM lose little to their 1.4M to 2.3M useless prefetches on our platform. The native SPP-v2 crashes on CRm, which is the cross in the figure, so its geometric mean speedup is taken over 39 workloads. SPPAM is never below no prefetching on the 40 workloads, but it is above AMPM on only 3 of them. The reason is that the two platforms work under different conditions. Our configuration is a 64 KB last-level cache with microbenchmarks, while the SPPAM paper uses a 2 MB cache and longer traces. The conclusion is the same at the other attachment point (Fig.~\ref{fig:sppam}(e)). Whether a design is better on our platform therefore depends on the platform and the workloads.

\subsection{Reproduction of Bullseye}\label{sec:bullseye}

\begin{figure}[tbp]
\centering
\infig{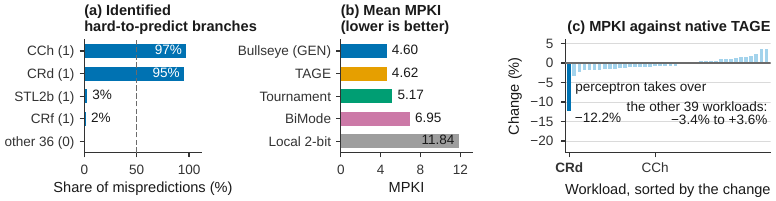}
\caption{Comparison of the generated Bullseye with the native branch predictors: (a) hard-to-predict branches identified by Bullseye, the length of a bar being their share of the mispredictions of the workload and the number in brackets their count; (b) mean MPKI over the 40 workloads, lower being better; (c) change of the MPKI of Bullseye against native TAGE on each workload}\label{fig:bullseye}
\end{figure}

Bullseye is a branch predictor. Its model was generated and checked as in Sect.~\ref{sec:sppam}, with the design description written by hand from the paper and the evaluation on all 40 workloads. Bullseye has 2 parts in its mechanism, the identification of hard-to-predict branches and the takeover by a perceptron. Fig.~\ref{fig:bullseye} gives runtime evidence of the 2 parts. (a) shows the hard-to-predict branches identified by Bullseye, (b) gives the mean mispredictions per kilo-instruction (MPKI) of Bullseye and of the 4 native branch predictors over the 40 workloads, and (c) gives the change of the MPKI of Bullseye against native TAGE on every workload.

\para{a) Identification of hard-to-predict branches.} Fig.~\ref{fig:bullseye}(a) shows the hard-to-predict branches identified by Bullseye. The generated model identified 4 hard-to-predict branches. On CCh and CRd, the identified branch accounts for 97.3\% and 95.0\% of the mispredictions of the workload, both far above the 50\% dashed line in the figure. There is one each on STL2b and CRf, accounting for 3\% and 2\%; the remaining 36 workloads have no identified branch. This agrees with the conclusion of the Bullseye paper that a few branches contribute more than half of the mispredictions.

\para{b) Perceptron takeover.} The other half of Bullseye is the perceptron takeover, which the statistics show. Over the 40 workloads, the perceptron reached strong confidence on 229 thousand queries, all on CRd. By commit statistics, the perceptron took over 3,186 times, and about 80\% of its predictions were correct. The MPKI on CRd is 1.43 against 1.63 for the native TAGE, a 12.2\% reduction in mispredictions. The branch condition of CCh is taken from a random array; the perceptron does not reach strong confidence on it and is not adopted. The gain of the perceptron is therefore concentrated on CRd. Fig.~\ref{fig:bullseye}(c) shows this difference on every workload: among the 40 workloads, only on CRd does the MPKI change by more than 4\%, and on the other 39 it changes by between $-$3.4\% and 3.6\%. The mean MPKI of the model is 4.60 against 4.62 for the native TAGE (Fig.~\ref{fig:bullseye}(b)) and 4.62 to 11.84 for the 4 native branch predictors. This model satisfies all the acceptance conditions stated in the specification. When the code is read against the specification, the identification of hard-to-predict branches, the trial statistics, the strong-confidence decision and the arbitration agree with it.

Mechanism statistics therefore show which mechanism of a design is at work. Comparing the IPC of a model with a configuration that does not use the mechanism only finds models in which the mechanism fails as a whole, such as the ISB model that issues no prefetches in Sect.~\ref{sec:fidelity}. Mechanism statistics together with reading the code against the specification form the complete basis for checking a reproduced model.

\subsection{Model evolution}\label{sec:evoeval}

This section examines whether EVO can improve a basic design and whether the improvement carries over beyond the training workloads. We chose a weak basic design as the seed in each domain and ran 3 independent evolutions, each following the $(1+\lambda)$ elite evolution. The seeds of the 3 domains are MRURP, TaggedPrefetcher and LocalBP. Each evolution has a budget of at most 3 iterations with 3 candidates each, and stops after 2 consecutive iterations without improvement. Evolution evaluates the candidates only on the 3 workloads of the sensitive workload set; these 3 workloads are the training workloads of Sect.~\ref{sec:evo}. After evolution, we re-tested the best of the 3 runs on all 40 workloads, outside the evolution flow.

\begin{figure}[tbp]
\centering
\infig{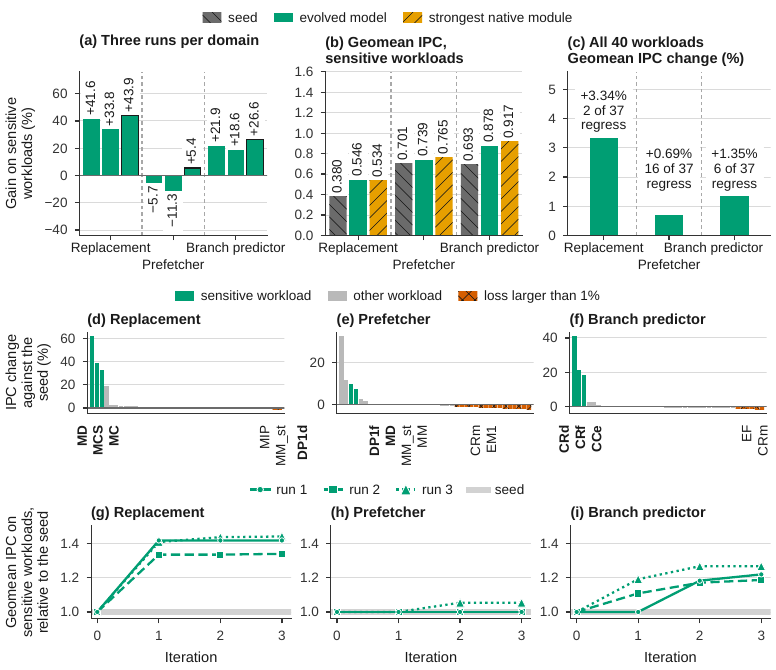}
\caption{Evolution results in the 3 domains: (a) IPC gain of the 3 independent evolutions on the sensitive workload set, (b) geometric mean IPC on the sensitive workload set, the seed and the strongest native module hatched, (c) change of the best evolved model on all 40 workloads and the number of non-sensitive workloads whose IPC drops by more than 1\%, (d) to (f) change of the best evolved model against the seed on each workload, the losses larger than 1\% hatched, and (g) to (i) best-so-far geometric mean IPC relative to the seed of each evolution against the iteration, the 3 runs told apart by line style and marker and the grey line marking the seed}\label{fig:gain}
\end{figure}

Fig.~\ref{fig:gain} shows the evolution results of the 3 domains. (a) is the gain of the 3 independent evolutions, (b) also plots the strongest native module of each domain besides the seed and the evolved model, and (c) is the re-test of the best run on all 40 workloads; Table~\ref{tab:gain} lists the values in (a). Panels (d) to (f) give the change of the best evolved model against the seed on every workload, and panels (g) to (i) the best-so-far geometric mean IPC of each evolution over the iterations, in the 3 domains.

\begin{table}[tbp]
\caption{Improvement of the geometric mean IPC over the seed on the sensitive workload set}\label{tab:gain}%
\tablebodyfont
\begin{tabular*}{\textwidth}{@{\extracolsep\fill}llll@{}}
\toprule
Domain & Seed & 3 runs & Best \\
\midrule
Replacement & MRURP & +41.6\% / +33.8\% / +43.9\% & +43.9\% \\
Prefetcher & TaggedPrefetcher & $-$5.7\% / $-$11.3\% / +5.4\% & +5.4\% \\
Branch predictor & LocalBP & +21.9\% / +18.6\% / +26.6\% & +26.6\% \\
\botrule
\end{tabular*}
\end{table}

In Fig.~\ref{fig:gain}(a), the 3 runs of the replacement domain gain +41.6\%, +33.8\% and +43.9\%, and those of the branch predictor domain +21.9\%, +18.6\% and +26.6\%; all 3 repeats of the 2 domains are positive. In the prefetcher domain only 1 run is positive, with a gain of +5.4\%; the other 2 are $-$5.7\% and $-$11.3\%.

\para{a) Comparison with the strongest native implementation.} In Fig.~\ref{fig:gain}(b), the evolved model of the replacement domain surpasses the strongest native implementation of the domain. The geometric mean IPC of the best evolved model on the sensitive workload set is 0.546, above the 0.534 of LRU, by 2.3\%. This is the only domain in which evolution surpasses the strongest native implementation. The evolved models of the prefetcher and branch predictor domains reach 0.739 and 0.878, and the strongest native implementations are 3.6\% and 4.5\% higher.

\para{b) Re-test on all workloads.} In Fig.~\ref{fig:gain}(c), the geometric mean IPC of the best model of the 3 domains relative to the seed over all 40 workloads changes by +3.34\%, +0.69\% and +1.35\%. The best model of the replacement domain improves 8 of the 37 non-sensitive workloads by more than 1\% and lowers the IPC of 2 by more than 1\%. The best model of the branch predictor domain lowers the IPC of 6 workloads by more than 1\%. The best model of the prefetcher domain lowers the IPC of 16 workloads by more than 1\%, by between 1.1\% and 2.5\%. Over the 37 non-sensitive workloads as a whole, the geometric mean IPC improves by only 0.32\%. Neither its gains nor its losses fall on the sensitive workloads; paragraph d) explains why.

\para{c) The best models.} The best model of each domain can be stated in one sentence. The best model of the replacement domain is a protected LRU: each line has a saturating hit counter, lines with 3 hits are protected, and eviction chooses the least recently used line only among the unprotected lines. The best model of the prefetcher domain adds a 64-entry stride table indexed by the program counter (PC) to next-line prefetching and adjusts the prefetch depth by whether the block prefetched last time was hit. The best model of the branch predictor domain extends the single-level local predictor to two levels and combines it with a gshare of 16-bit global history in a selector that chooses per branch. The best evolution of the replacement domain reached the best model in 3 steps. The first step flipped the eviction direction of the seed from evicting the most recently used (MRU) line to evicting the least recently used one, that is, from MRU to LRU; this step raised the geometric mean IPC by 40.7\% over the seed. The second step added the hit counter and the protection to LRU, and the third raised the protection threshold from 2 hits to 3; the two together added 3.2 percentage points. The improvement therefore came mainly from existing mechanisms.

\para{d) Gains and losses in the prefetcher domain.} The gains of the prefetcher domain do not fall on the sensitive workloads. In Fig.~\ref{fig:gain}(e) the largest gains are on MM\_st and MM, +32.4\% and +11.3\%. They are not in the sensitive workload set and rank fourth and fifth in the calibration. The sensitive workloads DP1d and MD improve by 9.7\% and 7.1\%, and DP1f by $-$0.3\%. The reason is that the calibration and the evolution measure different quantities. The calibration measures the demand of a workload for prefetching, namely the difference between having a prefetcher and having none. Evolution starts from TaggedPrefetcher, and what it can gain on a workload depends on the distance between the seed and the best prefetcher of the domain on that workload. Over the complete runs of the re-test, the IPC of the seed on DP1d, DP1f and MD already reaches 88.2\%, 98.2\% and 88.6\% of SlimAMPM, the strongest native prefetcher of the domain, which leaves a headroom of 13.4\%, 1.8\% and 12.8\%. On MM and MM\_st the seed is 5.8\% and 6.0\% slower than no prefetching, and the IPC of SlimAMPM is 2.46 and 2.27 times that of the seed. The replacement and the branch predictor domain do not have this discrepancy. Their seeds, MRURP and LocalBP, are the weakest of the calibrated modules on their sensitive workloads, and the 3 sensitive workloads also have the largest headroom over the seed.

The losses on the 16 workloads come from a trade-off of the best model. Against the seed, the fallback of the best model issues 1 next-line prefetch at a miss instead of 2 and deepens only as hits are observed, and the stride table issues a prefetch only after the same instruction shows the same stride on 4 accesses. The prefetches are therefore more accurate, and the first access to a line is prefetched later. The trade-off pays off on MM and MM\_st. Under the seed each of them has about 296 thousand requests to memory, and 292 thousand and 355 thousand of the prefetches issued by the seed are useless. The best model reduces the requests to memory by 20.9\% and 6.5\% and the L1D misses that have to start a fetch of their own by 7.2\% and 28.7\%, so the cycle count falls by 10.2\% and 24.5\%. On DP1d and MD the best model has 2.07 and 1.19 times the useful prefetches of the seed, and the total waiting time of L1D misses falls by 21.1\% and 16.3\%. The 16 workloads that lose get no such benefit. They have between 1,818 and 7,358 requests to memory, so reducing useless prefetches helps little. On them the best model issues 0.3\% to 10.6\% fewer prefetches and has 43.3\% to 57.9\% more useful ones, but the L1D misses that have to start a fetch of their own increase by 1.0\% to 36.1\%, by more than 20\% on 15 of the 16. Such a miss waits for the whole fetch, so the total waiting time of L1D misses does not fall; it changes by between $-$3.0\% and 9.0\%.

The training workloads of evolution should therefore be calibrated by the headroom over the seed rather than by the demand for prefetching. The 3 domains of this section share the sensitive workload set calibrated in Sect.~\ref{sec:setup}, so the prefetcher domain has a training workload with a headroom of only 1.8\%.

\para{e) Control with seeds that have little headroom.} The fluctuation of evolution is related to the headroom of the seed. To confirm this, we started from 2 stronger designs of the domains, LRU and StridePrefetcher, and ran 2 independent evolutions from each. The changes of these 4 evolutions lie between $-$1.3\% and +0.8\%. These 2 seeds are already close to the frontier of their domains, and evolution finds no improvement under the same budget.

\para{f) Statistics by path.} We pool the 27 evolution runs of Sects.~\ref{sec:evoeval} and~\ref{sec:models}. These 27 evolutions generated 228 candidate models, of which 140 passed \fl{Test} and \fl{Evaluate}. 22 evolutions obtained a valid candidate; the best candidate of these came from \fl{fine-tune} in 8 cases, from \fl{combine} in 9 and from \fl{new mechanism} in 5. In 4 of the 5 evolutions whose best candidate came from \fl{new mechanism}, the evolution did not achieve a positive gain. The mechanisms used by the best candidates obtained through the \fl{new mechanism} path are also existing ones. For example, in one run of glm-5.3-flash in the prefetcher domain the best candidate adds to the fallback prefetch of the seed a stride table indexed by the program counter with confidence counters, and prefetches along the stride when the confidence is high enough, which is what a stride prefetcher does.

\subsection{Evaluation across LLMs}\label{sec:models}

This section examines whether the conclusions above depend on a particular LLM.

\begin{figure}[tbp]
\centering
\infig{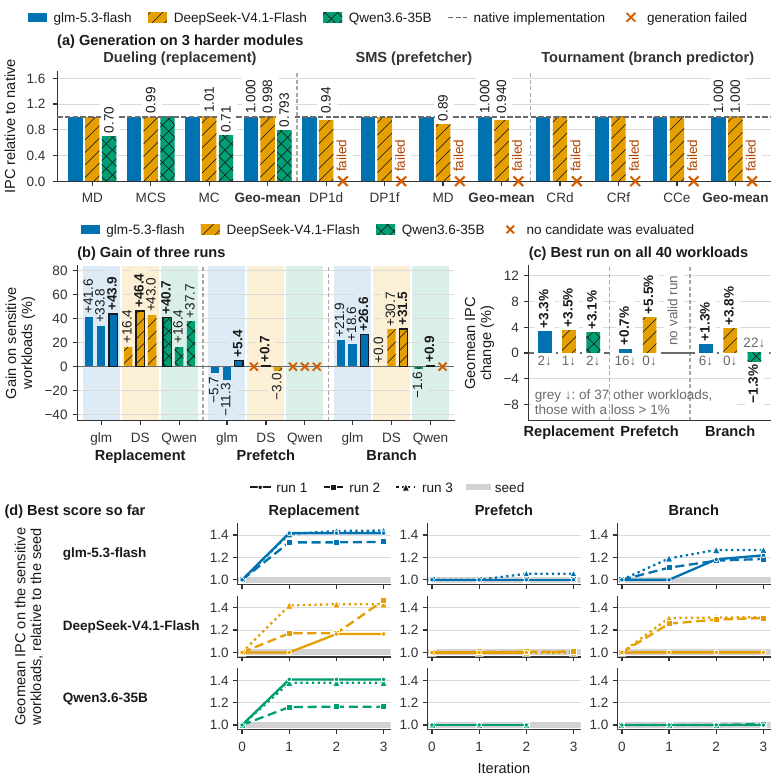}
\caption{Results of the 3 LLMs, one color and hatch for each: (a) generation results on 3 harder modules, as IPC relative to the native implementation; (b) gain of the 3 evolutions on the sensitive workload set, the 3 bars of an LLM being its 3 runs, the best run with a dark rim and a cross marking an evolution with no candidate that passed evaluation; (c) change of the geometric mean IPC of the best run of each LLM on all 40 workloads, the number beside a bar, and the number of non-sensitive workloads on which the IPC drops by more than 1\%, the grey number at its foot; (d) best-so-far geometric mean IPC of the 27 evolutions relative to the seed against the iteration, one row per LLM and one column per domain}\label{fig:models}
\end{figure}

\para{a) Generation.} The generation experiment was run on 3 harder modules, Dueling, SMS and Tournament. In Sect.~\ref{sec:fidelity}, glm-5.3-flash generated models of these 3 modules with the highest or nearly the highest grade of fidelity, and their generation cost was also high within their domains. Fig.~\ref{fig:models}(a) gives the results, with one color for each of the 3 LLMs; the 3 modules form 3 groups, and within a group each LLM has 4 bars, the first 3 for its IPC ratios on the 3 sensitive workloads and the fourth for the geometric mean; the dashed line is the native implementation, and a cross marks a failed generation. glm-5.3-flash and DeepSeek both generated all 3 modules, and Qwen only 1. The Tournament generated by DeepSeek is bit-exact with the native implementation, and the IPC ratios of Dueling and SMS are 0.9985 and 0.940. The low ratio of SMS is because the model of DeepSeek issued too many prefetches. On DP1d it issued 1.58 times as many prefetches as the native implementation, with a prefetch accuracy of 54\% against 92\%. The only module Qwen generated is Dueling, with an IPC ratio of 0.794; its L2 hit rate on MD and MC is only 0.0\% to 0.1\%.

\para{b) The best run.} The 2 locally served models each ran 9 independent evolutions under the protocol of Sect.~\ref{sec:evoeval}. Fig.~\ref{fig:models}(b) and (c) compares them with the results of glm-5.3-flash; the 2 panels correspond to Fig.~\ref{fig:gain}(a) and (c), and each LLM is represented by its own best run in the re-test. In Fig.~\ref{fig:models}(b) each domain is divided into 3 groups, one group for the 3 runs of one LLM, and a bar is the gain of one run. The best result of DeepSeek is higher than that of glm-5.3-flash in the replacement and branch predictor domains, +46.4\% against +43.9\% and +31.5\% against +26.6\%. In the prefetcher domain, DeepSeek gains only +0.7\% on the sensitive workload set, below the +5.4\% of glm-5.3-flash. None of the 3 Qwen evolutions in the prefetcher domain had a candidate that passed evaluation, which the figure marks with a cross. In Fig.~\ref{fig:models}(c), the prefetcher model of DeepSeek improves by 5.54\% in the re-test on the 40 workloads, and the gain comes mainly from workloads outside the sensitive workload set: 25 of these 37 workloads improve by more than 1\%, and none drops by more than 1\%. The best model of glm-5.3-flash improves by only 0.69\% in the re-test, with 16 workloads dropping by more than 1\%. For the same domain and the same set of evaluation workloads, the results of 2 evolutions behave very differently on the remaining workloads; the result of evolution therefore depends on the model used and on the individual run.

\para{c) Fluctuation.} The results of DeepSeek fluctuate more. Its 3 gains in the replacement domain are +16.4\%, +46.4\% and +43.0\%, and 1 of its 9 evolutions had no candidate that passed evaluation. Qwen fluctuates still more. 4 of its 9 evolutions had no candidate that passed evaluation, and its 3 evolutions in the prefetcher domain produced no model that could be re-tested. The best model of Qwen in the replacement domain passed the re-test, with a geometric mean IPC gain of 3.13\% and 2 non-sensitive workloads dropping by more than 1\%. Its best model in the branch predictor domain gains 0.9\% on the sensitive workload set but drops by 1.31\% on the 40 workloads, with 22 non-sensitive workloads dropping by more than 1\%. The direction of the conclusions does not change with the model. Both flash-tier models complete the generation of the 3 modules and complete evolution in the 3 domains. The magnitude of the conclusions depends on the model: the generation of glm-5.3-flash is more stable, and DeepSeek has a higher ceiling in evolution. Fig.~\ref{fig:models}(d) gives the convergence of every evolution; each small panel holds the 3 runs of one LLM on one domain.

\subsection{Comparison with a general-purpose agent}\label{sec:baseline}

The experiments above show that A2S can generate and evolve models, but they do not answer how much of this comes from ISD and how much comes only from the capability of the LLM. The general-purpose agent baseline uses the same model and the same evaluation as A2S and receives only the task statement, without the flow of A2S; their difference therefore shows the effect of ISD. The setting of the baseline is given in Sect.~\ref{sec:setup}.

\para{a) Generation.} The generation experiment was run on 6 modules, a simple one and a complex one from each domain. Table~\ref{tab:baseline} gives the results, as the geometric mean IPC of the generated model on the sensitive workload set relative to the native implementation. A2S generated all 6 modules, and the baseline only 1. The LRU that the baseline generated has the same IPC as the native implementation on the 3 sensitive workloads. Of the 5 failed modules, the sessions of Dueling and TAGE spent their steps on reading code and had not written a module file when the steps ran out. The source files of the native implementations are unreadable to the baseline; the session of Dueling therefore used \texttt{strings}, \texttt{nm} and \texttt{objdump} to inspect the object files of the native modules in the build tree, looking for interface information in the symbols and the disassembly, and the session of TAGE also inspected the debug information in the object files. The sessions of Stride, BOP and LocalBP wrote their modules and compiled them again and again, and the code still had errors when the steps ran out. Stride called a method that does not exist on the saturating counter class and referenced an undeclared function, the parameter file of BOP did not import the \texttt{Param} class, and LocalBP referenced a debug flag that does not exist. The baseline first wrote its module files at steps 9, 31, 36 and 43 (LRU, BOP, LocalBP and Stride); the median position at which A2S first wrote model code is the 10th call.

\begin{table}[tbp]
\caption{Generation results of the general-purpose agent baseline and A2S on the 6 modules, as the geometric mean IPC on the sensitive workload set relative to the native implementation}\label{tab:baseline}%
\tablebodyfont
\begin{tabular*}{\textwidth}{@{\extracolsep\fill}lcc@{}}
\toprule
Module & A2S & Baseline \\
\midrule
LRU & 1.000 & 1.000 \\
Dueling & 1.000 & Failed\tnote{a}, no module file written \\
Stride & 1.000 & Failed\tnote{a}, compile error \\
BOP & 1.008 & Failed\tnote{a}, error in the parameter file \\
LocalBP & 1.000 & Failed\tnote{a}, compile error \\
TAGE & 0.839 & Failed\tnote{a}, no module file written \\
\botrule
\end{tabular*}
\footnotetext[a]{Failed means that no model that compiles and runs was obtained}
\end{table}

\begin{figure}[tbp]
\centering
\infig{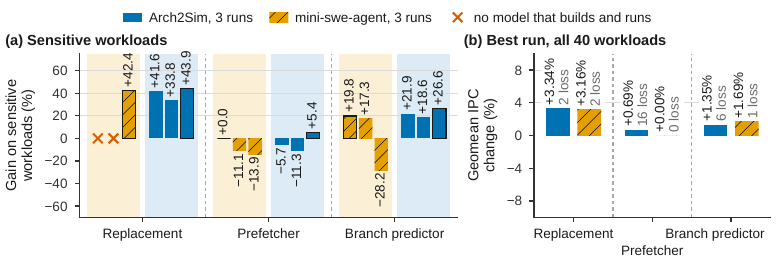}
\caption{Evolution results of the general-purpose agent baseline and A2S: (a) IPC gain on the sensitive workload set, the 3 orange hatched bars and the 3 blue bars in each domain being the 3 evolutions of the baseline and of A2S, the best run outlined and a cross marking an evolution that left no model that builds and runs; (b) change of the geometric mean IPC of the best run of each on all 40 workloads (the black number) and the number of non-sensitive workloads whose IPC drops by more than 1\% (the grey number)}\label{fig:mini}
\end{figure}

\para{b) Evolution.} The 3 evolutions of A2S are those of Sect.~\ref{sec:evoeval}; the baseline also ran 3 evolutions in each domain. Fig.~\ref{fig:mini} gives the results; the 2 panels correspond to Fig.~\ref{fig:gain}(a) and (c). 2 runs of the baseline left code that does not compile when the steps ran out, so that there is no model to evaluate; they are drawn as crosses, and both are in the replacement domain. The one run of the baseline that succeeded in the replacement domain gains 42.4\%, within the range of the 3 runs of A2S. The 3 runs of the baseline in the prefetcher domain all fail to improve; the model left by the best of them behaves like the seed. In the branch predictor domain the baseline gains 19.8\%, 17.3\% and $-$28.2\%, all below the 3 runs of A2S. In the re-test on the 40 workloads, the best runs of A2S and of the baseline in the replacement domain improve by 3.34\% and 3.16\%, with 2 non-sensitive workloads dropping by more than 1\% in both cases. In the prefetcher domain the best run of the baseline is the one that behaves like the seed and does not change, whereas the best run of A2S improves by 0.69\% with 16 workloads dropping by more than 1\%. In the branch predictor domain the best run of the baseline improves by 1.69\% with 1 non-sensitive workload dropping by more than 1\%, and the best run of A2S by 1.35\% with 6.

\para{c) Source of the difference.} The baseline fails at the interface in generation. Of the 4 modules for which it wrote code, 3 still had errors at the end, 2 compile errors and 1 error in the parameter file; the other 2 ran out of steps while finding out the interface. The domain knowledge cards and the interface templates of A2S give these conventions, and the \fl{Write--test--repair loop} and the repair sessions correct such errors within the sessions. The gap between the 2 groups in evolution is smaller than in generation. The reason is that evolution starts from a model that already runs, and the baseline can simulate and compare after every change, whereas generation must produce a complete module with a correct interface. The 2 groups use a similar number of LLM calls in one evolution (Sect.~\ref{sec:setup}). The gap still shows in 3 respects. First, 2 runs of the baseline left code that does not compile when the steps ran out, whereas every evolution of A2S takes a candidate that passed evaluation as its best model, and all 9 evolutions obtained a model that runs. Second, the best run of A2S is higher than the best run of the baseline in all 3 domains, by only about 1.5 percentage points in the replacement domain and by more in the prefetcher domain and the branch predictor domain. Third, 4 runs of the baseline did not achieve a positive gain; A2S has 2 such runs, both in the prefetcher domain. The effect of ISD is to make the results reach the capability ceiling of the LLM steadily. The \fl{fine-tune} path of evolution provides evidence of the interface problem from another side. The \fl{fine-tune} path does not pass through the \fl{Write--test--repair loop}, so the LLM must write all 3 files of a candidate in one output. Of the 27 \fl{fine-tune} candidates of glm-5.3-flash, 9 were invalidated because they failed to compile. The \fl{combine} candidates and the \fl{new mechanism} candidates, which pass through the loop, also number 27 each, and only 3 and 0 of them were invalidated for failing to compile. We examined the failure records of the \fl{fine-tune} path: in 5 of them the parameter file used the \texttt{Param} class without importing it. This shows that even when the interface is available for reference in the code of \fl{Parent}, what the LLM writes in one pass still contains errors, while such errors in a candidate that passes through the \fl{Write--test--repair loop} can be corrected.

\subsection{Overhead}\label{sec:overhead}

Generating the 30 modules took about 20 hours of serial time and 905 LLM calls in total, without human intervention. The median number of calls per module is 16, 36 and 42 for replacement policies, prefetchers and branch predictors. The 30 modules used about 13 million tokens in total, of which 10.75 million were input and 2.48 million output. Generating SPPAM and Bullseye took 44 minutes and 22.5 minutes. Each evolution used 35 to 94 LLM calls and 200 thousand to 700 thousand input tokens, and took about 1 hour.

\section{Future work}\label{sec:future}

\para{Complete microarchitectural modeling.} This paper generates one module at a time, and the interface is a closed set of hooks. The next step is to extend the same division of labor to other extension points of the simulator, such as custom instructions, pipeline structures and the memory hierarchy, so that one design description describes a complete processor configuration. The object of generation and evolution then changes from a module to the microarchitecture as a whole, and the cooperation among modules also falls within the scope of generation.

\para{Modeling that starts from RTL.} The design descriptions in this paper are written by hand, the generated models are judged by comparison with the native implementations, and a design without a native implementation can only be checked through its mechanism statistics. For a design already implemented in RTL, modeling can start from the RTL. The agent can read the interfaces of the units, the timing of the pipeline and the blocking conditions of each stage from the RTL, write them into a design description, and generate the model in gem5 through the same flow, with the results of RTL simulation as the reference. The design description is then no longer a prerequisite of modeling but a product of the process, and the models of new designs also have a reference to compare with.

\para{Advancing the ability of LLMs to design microarchitectures on their own.} The generation experiments in this paper produced models bit-exact with the native implementations, while the improvements found by evolution are mainly re-implementations or combinations of existing mechanisms, which shows that the implementation ability of the LLM is stronger than its design ability. Letting the LLM propose new microarchitectural mechanisms on its own is a harder problem than reproducing a design. It requires the LLM to understand the behavior of the workloads and the limits of the resources, rather than only screening candidates by the rise and fall of the IPC, and it requires the LLM to master existing design knowledge and propose new mechanisms on that basis. What we hope to see is an evolved model that uses mechanisms absent from existing designs and holds up on more workloads.

\section{Conclusion}\label{sec:conclusion}

This paper presents A2S, an agent framework for generating and evolving models in CPU simulators. By interface-semantics decoupling, A2S builds microarchitectural models from natural language, including the branch predictors of the pipeline front end and the prefetching and replacement mechanisms. The mechanical layer generates and validates the interface from templates, and the LLM understands the microarchitectural semantics, writes the code and corrects errors in real builds and simulations. We further design an evolution mechanism: it runs a $(1+\lambda)$ elite evolution from a model shipped with gem5, with the geometric mean IPC on the training workloads as the fitness. Of the 30 generated models, 21 are within 0.3\% of the native implementations, and the evolved model surpasses the strongest native implementation in the replacement domain. A2S explores the capability boundary of LLMs in building microarchitectural models and offers some guidance for the rapid pre-silicon design of processors.

\backmatter

\section*{Declarations}

\bmhead{Funding}
Detailed funding information will be updated during the possible revision stage.

\bmhead{Competing interests}
The authors have no competing interests to declare that are relevant to the content of this article.

\bmhead{Ethics approval and consent to participate}
Not applicable.

\bmhead{Consent for publication}
Not applicable.

\bmhead{Data availability}
The workloads are the 40 microbenchmarks of the repository Extremely Simple Microbenchmarks~\cite{nowatzki2015microbench}, used at commit c20e4a1, and the simulator is gem5 v25.0.0.1. The data generated during the study will be made openly available upon acceptance.

\bmhead{Materials availability}
Not applicable.

\bmhead{Code availability}
The code will be open-sourced upon acceptance.

\bmhead{Author contribution}
Siqing Fu: Conceptualization, Methodology, Software, Validation, Investigation, Writing -- original draft. Xin Liu: Conceptualization, Supervision. Feng Guo: Conceptualization, Supervision, Funding acquisition.

\bmhead{Use of AI tools}
During the preparation of this work the authors used generative artificial intelligence (AI) tools (GLM-5.4) to polish the language of the manuscript, and used large language models as the experimental backend of the framework under study. All scientific content originates from actual experiments designed and conducted by the authors, who reviewed and edited the content as needed and take full responsibility for the content of the published article.

\clearpage

\bibliography{main}

\end{document}